\documentclass[preprint]{article}
\usepackage{aaai2027}%
\usepackage{subcaption}
\usepackage{amsmath}
\usepackage{amsthm}
\usepackage{times}%
\usepackage{helvet}%
\usepackage{courier}%
\usepackage[hyphens]{url}%
\usepackage{graphicx}%
\usepackage{natbib}%
\usepackage{caption}%
\usepackage{algorithm}
\usepackage{algorithmic}
\usepackage{xspace}
\newcommand{\arterial}{\ensuremath{\textsc{Arterial}}\xspace}
\newcommand{\arterialR}{\ensuremath{\textsc{Arterial}_\text{R}}\xspace}

\newtheorem{theorem}{Theorem}

\newtheorem{lemma}{Lemma}
\newtheorem{definition}{Definition}

\DeclareCaptionStyle{ruled}{labelfont=normalfont,labelsep=colon,strut=off}%
\title{\arterial: Practical and Complete Multi-Agent Path Finding in Polynomial Time}
\author {
    Andy Li,
    Daniel Harabor
}
\affiliations{
    Monash University\\
    \{Andy.Li,Daniel.Harabor\}@monash.edu
}

\begin{document}

\maketitle

\begin{abstract}
Polynomial-time algorithms with completeness guarantees -- such as TASS and PMR -- are often overlooked
in the literature of Multi-Agent Path Finding (MAPF). An often cited drawback is
is that output solutions are many times larger than  competing  search-based solvers
such as anytime-optimal LaCAM2 (non-polynomial) or policy-based solvers such as PIBT
(incomplete).
In this paper we describe \arterial, a new MAPF algorithm which (i) runs in polynomial time
(ii) guarantees completeness on every connected finite graph and; (iii)
usually outputs solutions that are within a few factors of optimal.
\arterial works by decomposing the graph into a component tree and then
using a combination of local and global policies to guide each agent towards its goal.
We evaluate our method across five well-known MAPF domains using both standard instances and
newly generated ones featuring dense environments and up to 500,000 simultaneous agents.
\arterial solves all (400K+) considered problems, compared to PIBT which solves 58\%.
Compared to TASS and PMR,  which offer similar completeneess guarantees,
\arterial, produces solutions which have up to thousands of times smaller cost.
We find that our computed costs are comparable with those of LaCAM2,
which produces time/memory-out in high density and/or large agent settings.
\end{abstract}

\section{Introduction}
The Multi-Agent Path Finding (MAPF) problem asks us to navigate a team of agents across a map, from start positions to goal locations such that no two agents collide.
The ability to solve MAPF problems in congested environments, and at scale, is important for a variety of current and
emerging industrial applications.  For example, Amazon's largest automated warehouses approach 10,000 goods-carrying robots~\cite{sc247-amazon-robots}. Meanwhile the emergence of autonomous electric vehicles in cities will require computing coordinated paths for hundreds of thousands of simultaneous vehicles~\cite{shladover2021opportunities,maheo2021customised}.

At this scale, only rule-based solvers
~\cite{Luna2011PushSwap,Wang2011MAPP,Khorshid2011TASS,2014_push_rotate,Yu2015PebbleRotate}
guarantee to produce solutions in polynomial time. Unfortunately these
algorithms are blind to cost: they treat MAPF as a pebble motion
problem~\cite{Kornhauser1984}, typically moving one agent while other
agents wait. Their output plans are often impractically long.

Search-based solvers, by contrast, actively optimise plan length. Unfortunately these
gains come at the expense of non-polynominal runtimes, incompleteness, or both.
Leading examples include offline optimal solvers such as BCP2~\cite{lam2025low}
and CBSH2-RCT-CHB~\cite{shen2023beyond}),  which tackle up to several hundred
agents, bounded suboptimal solvers such as
F/EECBS~\cite{chan2022flex,chan2026flow}, which tackle hundreds more, as well as
local-search and anytime-optimal algorithms, which can scale to thousands of
agents without any guarantees -- e.g., MAPF-LNS2~\cite{li2022mapf} -- or else
produce time- / memory-out long before completing any proof; e.g.,
LaCAM2~\cite{Okumura2023LaCAM}.
\begin{table}[t!]
\centering
\small
\setlength{\tabcolsep}{3pt}
\begin{tabular}{@{\extracolsep{\fill}}lccccc@{}}
\hline
{\bf Solving Process} & {\bf Complete} & {\bf P-time} & {\bf Dense} & {\bf Scale} & {\bf Costs} \\
\hline
Search-based & $\surd$ & $\times$ & $\times$ & $\times$ & Global \\
Policy-based & $\times$ & $\surd$ & $\surd$ & $\surd$ & Guided \\
Rule-based & $\surd$ & $\surd$ & $\surd$ & $\surd$ & Blind \\ \hline
\textbf{\arterial} (new!) & $\surd$ & $\surd$ & $\surd$ & $\surd$ & Guided \\ \hline
\end{tabular}
\caption{Taxonomy of MAPF solving processes. We consider run-time guarantees (complete, polynomial),
practicality to different types of emerging problems (high agent density, thousands of agents)
and how solution costs are determined (global optimisation, policy guidance or oblivious).
}
\label{tab:compare}
\end{table}
An interesting middle-ground is introduced by PIBT~\cite{Okumura2022PIBT}.
This iterated policy-based solver (incomplete, suboptimal, polynomial)
repeatedly plans agents' next moves using a recursive priority
ordering. PIBT guarantees {\em conditional reachability}: i.e., the highest priority agent
can  always reach its destination if the graph is 2-edge connected.
Since every agent eventually receives highest priority, the algorithm makes
steady progress toward a solution, even when some locations are not 2-connected.
A main drawback is deadlocks -- in dense or congested settings PIBT
traps agents in corridors and in dead-end regions without recourse.

Table~\ref{tab:compare} gives a categorisation of related works and compares
them with \arterial, a new hybrid (rule- and policy-based) hierarchical planner
that combines the coordination strengths of PIBT with the guarantees of PMR~\cite{Yu2015PebbleRotate},
a pebble-motion rule-based solver.
To achieve this we partition the graph into \mbox{\em 2-edge connected components} (TECCs, for short),
and {\em branches} that join them.
We run PIBT inside the TECCs, where goal reachability is guaranteed, and we employ a
rule-based strategy to move agents between TECCs, thus avoiding deadlocks.
\arterial is the first cost-aware MAPF planner which runs in \emph{polynomial time}
and is {\em guaranteed complete} without making {\em any assumptions} about the topology of
the input map.

Empirically speaking, across 407,500 MAPF instances, drawn from five different domain maps, \arterial solves every instance, while PIBT solves 58\%.
The costs are within 1\% on average for co-solvable instances while leading rule-based solvers \
(TASS and PMR) can cost thousands of times more.
A comparable PIBT+PMR combination, which falls back on PMR where PIBT fails, produces costs 700 times larger.
We also report results from a high-scalability test, which shows \arterial is capable of solving problems
with up to 500K agents, compared to anytime LaCAM2 -- a leading algorithm which terminates with memory-out at 20K agents.

\section{Background}
\label{sec:background}
\label{sec:problem}
Classical MAPF~\cite{stern2019mapf} is a problem that takes an
undirected graph $G=(V,E)$ with $n =
|V|$ vertices (equiv. {\em cells}) and $E$ edges.
Each vertex is connected by an edge with up to four adjacent neighbours.
Situated on the map are a set of up to $p \leq n$ agents $A$. Each agent $a_i$
has a start vertex $s_i$ and a goal vertex $g_i$ (resp. {\em target} or {\em destination}).
No two agents share a start or a goal.
Agents move from one adjacent vertex to another or they can wait in place.
Each such {\em action} has unit cost. Time is discretised into timesteps $t \leq T$.
A {\em path} is a sequence of actions $\pi_i=[\pi_i(0),\pi_i(1),\dots,\pi_i(T)]$,
where $\pi_i(t)$ indicates the vertex occupied by $a_i$ at timestep $t \leq T$.
We thus have $\pi_i(0)=s_i$ and $\pi_i(T)=g_i$, with $T$ indicating the arrival time of the last agent at its goal.

{\bf Conflicts and Rotations: } When moving across the map agents have the potential to interact. We say that two agents $a_i$ and $a_j$ have a \emph{vertex conflict} at timestep $t$ if they attempt to occupy
the same vertex at the same time; i.e., $\pi_i(t)=\pi_j(t)$.
Similarly, we say that two agents have an \emph{edge conflict} if they attempt to traverse the same edge
in opposite directions at the same time; i.e., $\pi_i(t+1)=\pi_j(t)$ and $\pi_j(t+1)=\pi_i(t)$.
An action from time $t$ to $t+1$ is \emph{valid} if it has no edge or vertex conflict.
Note that an agent may enter a vertex that another agent leaves in the same timestep.
Hence the agents on a simple cycle may all advance one vertex at once, even when every vertex is occupied: a \emph{lockstep rotation}.
We say that a path $\pi_i$ is \emph{valid} if all its actions are.

{\bf Solutions and configurations:}
A solution to a MAPF problem (equiv. a valid {\em plan}) is a collection of valid paths $\Pi=\{\pi_1,\dots,\pi_p\}$.
The vertices occupied by all agents at timestep $t$ is called a \emph{configuration} $C_t=(\pi_1(t),\dots,\pi_p(t))$.
Note that in a valid plan no two agents of $C_t$ share a vertex.
Moreover, in the {\em final configuration}, $C_T$ every agent arrives at its goal.
The objective is to either minimise the sum of all agents travel cost (SoC), or the time for the last agent to arrive (Makespan).

\begin{figure}[t]
\centering
\includegraphics[width=\linewidth]{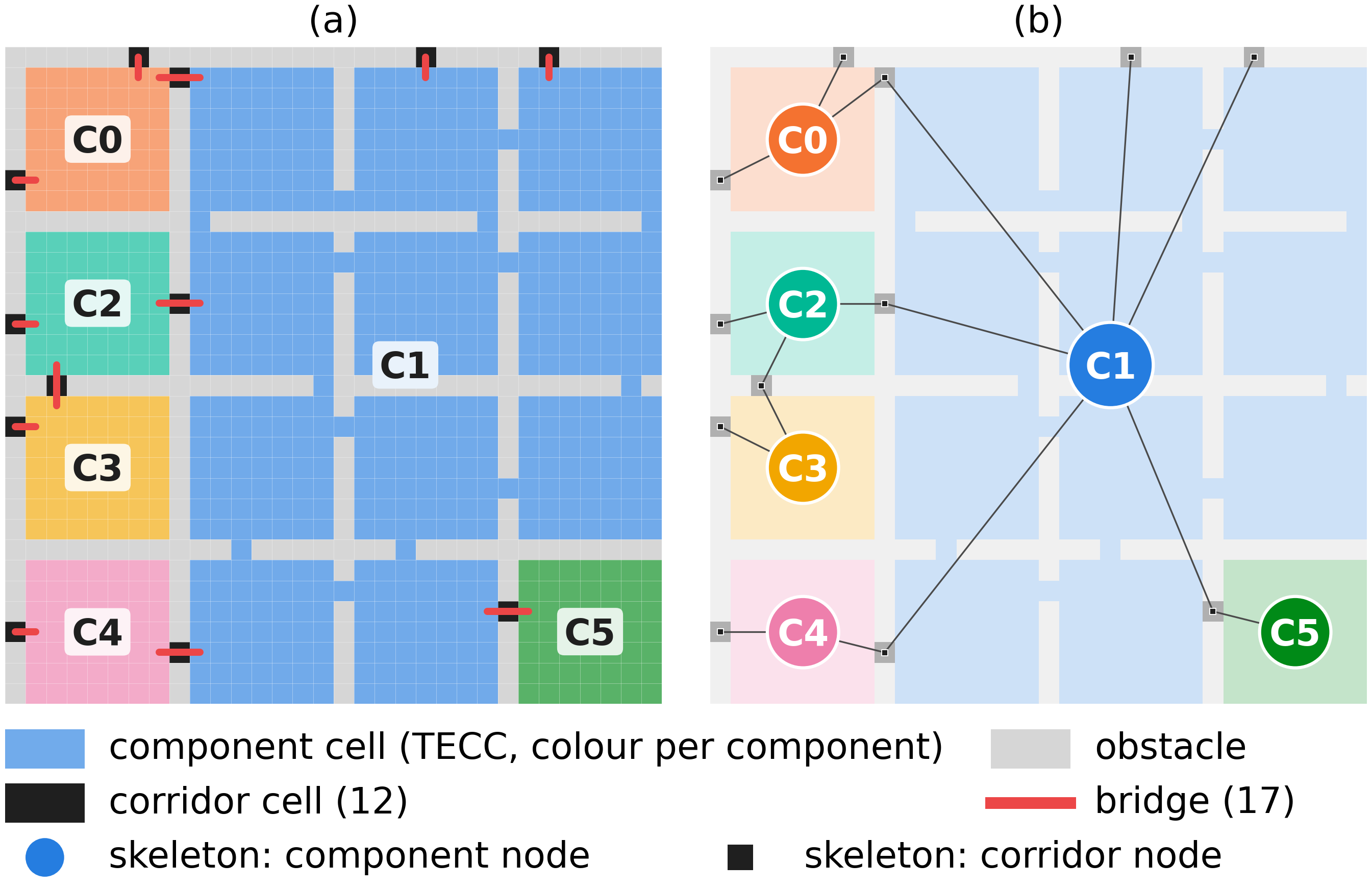}
\caption{
(a) shows the decomposition of a map. (b) shows how it is abstract into a skeleton tree.
}
\label{fig:partition}
\end{figure}

\subsection{Pebble Motion with Rotations}
\label{sec:pmr}
PMR is a MAPF problem restricted to just one move per timestep:
either one agent steps into an adjacent empty vertex, or the agents on one fully occupied cycle rotate together.
Both types of move are valid so every PMR plan is a valid MAPF plan.
\citet{Yu2015PebbleRotate} solve PMR under the vertex and edge conflicts above, with lockstep rotations, on every connected graph and for every number of agents.
Their approach partitions $G$ into two types of sets: {\em $2$-edge Connected Components} (TECCs)
and {\em branches}, which are the components of the graph that remain after removing all TECCs;
i.e., corridors, junctions and dead-ends.
\begin{definition}
A {\em TECC} (resp. {\em branch}) is a maximally-sized sub-graph s.t. every edge (resp. no edge) lies on a cycle.
\end{definition}
Subsequently contracting every TECC into a vertex turns $G$ into a {\em skeleton tree}.
Notice that inside a TECC rotations are always possible which means agents can always move, even when every vertex is occupied.
Inside a branch component agents can only move into an adjacent empty vertex, as in pebble motion on trees~\cite{Auletta1999Tree}.
Figure~\ref{fig:partition} shows an example of such decomposition.
\arterial uses the same partitioning scheme.

Solving PMR requires a sequence of {\em exhanges}, which
swaps pairs of agents using a series of moves and
results in at least one of the agents occupying its goal position.
An exchange requires $O(n^2)$ pebble-motion moves and leaves every other agent in place:
it moves the pair to a junction or TECC, where they can swap, and then returns them, undoing
every other move.
Exchanges run one after another, so agents reach their goals one or two at a time.
The plans are sound and polynomial, taking no more than $O(n^3)$ time. They are also very long:
on our benchmark PMR's sum of costs is a median 1,238 times longer than that of \arterial.

\subsection{PIBT}
\label{sec:pibt}
\citet{Okumura2022PIBT} recently introduced an incremental policy-based solver for MAPF.
In each timestep, agents choose their next vertex in priority order and then advance toward their goal.
The initial priority of each agent grows until that agent reaches its goal, then resets.
The choice of vertex at each timestep is determined by a pre-computed policy that identifies the next
preferred move to the destination; typically a perfect-distance heuristic, although other choices have
been considered; e.g.,~\cite{chen2024traffic,gandotra2025anytime,okumura2025lightweight}.
If the selected vertex is occupied, priority passes to the occupant in a recursive manner, so that
this next agent can move aside.  When stuck, the algorithm backtracks and the previous
(high priority) agent chooses a different vertex.
The last agent in a chain may enter a vertex just vacated, so a full cycle can rotate.
\begin{theorem}[Okumura et al.]
\label{thm:pibt}
If every pair of adjacent vertices of $G$ lies on a simple cycle, then PIBT brings every agent to its goal at some timestep $t\le\mathrm{diam}(G)\cdot|A|$.
\end{theorem}
The guarantee and bound comes from one simple fact: the highest-priority agent always gets its best vertex.
On a graph with a {\em branch} component however this guarantee fails, since an
agent can be blocked in a corridor with no cycle to clear it. Notice too that the guarantee is
weaker than completeness.

\subsection{MACGA}
Multi-Agent Corridor Generation Algorithm (MACGA)~\cite{pertzovsky2025macga} combines PIBT with a corridor rule: before an agent enters a narrow passage of cut vertices, it moves all agents inside the passage to free vertices outside it, then traverses the passage.
MACGA is incomplete.
Reachability requires at least as many free vertices as the longest corridor, applies only to the highest-priority agent and its total runtime is unbounded.
By contrast, \arterial handles these cases systematically through a hierarchical approach.
It is complete on every connected graph and runs in polynomial time, with no additional assumptions on the number of free vertices beyond those required for solvability.

\section{\arterial}
\label{sec:method}
\arterial uses the partitioning scheme of PMR.
To compute a plan for agents we use a hierarchical approach.
Our {\em high-level} policy tells agents how to
travel across the skeleton tree, to reach their goal component.
By contrast our {\em low-level} policy tells agents how
to navigate inside TECC components; either  toward their goal or toward
the next branch on the high-level path.
We analyse the theoretical properties of the algorithm.
Theorem~\ref{thm:reach} establishes a generalised notion of {\em reachability}.
It says every agent can reach their individual goal at least once.
\arterialR is an intermediate version of our algorithm which guarantees this property.
After all agents have reached their goal we run PMR; exchanging pairs of agents
until all are parked at their target locations.
This {\em complete} version of the algorithm guarantees to find a MAPF
solution if one exists (Theorem~\ref{thm:complete}).

\subsection{Partitioning\label{sec:partition}}
A {\em bridge} is an edge whose removal divides the graph.
We employ Tarjan's algorithm~\cite{Tarjan1972} to find every bridge in linear time.
The components which remain after removing all bridges are TECCs.
Recall that a TECC is a maximal 2-edge-connected component, while a branch is a
maximal subgraph comprised only of edges which are not on any cycle (i.e., bridges).
Branches themselves could be a tree; we refer to a sequence of degree-2 vertices as \emph{corridors},
and vertices with degree higher than 2 as the intersection of the tree.
Figure~\ref{fig:partition} shows an example on a small map, including the resulting skeleton tree.
Notice that there is only one path in the tree between any two vertices.

\subsection{Homes and Travellers}
\label{sec:roles}

We say that an agent has \emph{reached} its goal once it has occupied its goal
vertex. An agent's \emph{home} is the TECC that contains its goal; an agent
whose goal is a corridor cell is \emph{homeless}.
A \emph{traveller} is an agent that has
not reached its goal and is not in its home. A traveller in TECC $K$ has an
\emph{exit door}: the cell of $K$ at the bridge toward its goal in the skeleton.
Its \emph{route} is the sequence of vertices it steps onto from there: across
the bridge, along corridor cells, and up to the first
vertex of the next TECC, or up to its goal if that comes first. A traveller on a
corridor cell has a route that starts from that cell. An agent that is not a
traveller has no bridge to cross.
Either it is in its home, where PIBT brings it to its goal without leaving the TECC, or it has already reached its goal, which is all that reachability asks of it.

\subsection{Low-Level Policy: Within TECCs}
\label{sec:local}
Our low-level policy navigates agents inside a TECC: from their current position
toward their goal (when at home) or toward their exit door (when travelling).
Here we employ PIBT, which guarantees reachability.
Recall that a PIBT ``move'' advances all agents while PMR moves
advance either a single agent (to an adjacent cell) or a  cycle of agents
(moving in lockstep); all other agents wait.
Another advantage of PIBT is that moving agents follow a cost-minimising heuristic,
which helps to further reduce the length of their plans.

When selecting a next action each PIBT agent considers adjacent vertices in order of
distance to the current local goal in the current TECC $K$.
If no adjacent vertices are available, the agent waits in place (which causes PIBT to
backtrack).
After reaching its goal in $K$ an agent moves again only when pushed.
Our priority update scheme follows PIBT; i.e., an agent off its goal gains one per
timestep, and an agent on its goal drops to a constant below one, distinct for
each agent. A traveller outranks every agent of its TECC that is not a
traveller, and pushes such agents aside on its way to its exit door.
Note that a PIBT agent never considers any vertices outside of $K$ as its potential
next location (i.e., agents are never ``pushed in'' or ``pushed out'' of $K$ as part of low-level planning).
The only exception is moving between TECCs, which is left to the high-level policy.

\subsection{High-Level Policy: Across TECCs}
\label{sec:planner}
The high-level policy plans the paths of travellers as they cross from one TECC to another or directly to their goal, inside a corridor.
The planner computes paths over the skeleton tree, never the input graph.
Because the skeleton is a tree, there is a unique path from each agent’s skeleton vertex to its skeleton goal.
The high-level policy first greedily moves a traveller toward the branch containing its goal or toward the next TECC it must reach, whenever it is safe to do so (\textsc{Cross} operator).
If no agent can \textsc{cross} anymore, the policy applies the \textsc{Deliver} operator to move an agent directly to its goal by borrowing empty spaces from other TECC.

\paragraph{\emph{Cross} operator}
At a high level, the algorithm greedily attempts local crossings, allowing multiple crossings to occur simultaneously.
Once a crossing is committed, the cross operator moves the travelling agent \(a_i\) along its route on branch \(B_i\), either to the next TECC \(K'\) or to its goal \(g'\).
Before committing to a crossing, the algorithm performs three checks to ensure that the crossing is possible and guaranteed to finish.

\paragraph{Conditions of the cross}
\textbf{Condition 1} ensures agents has goal in $B_i$ do no cross with other.
If $a_i$'s route ends at its goal $g'$ in $B_i$, the crossing may start only if no crossing is in progress in $B_i$;
otherwise, only if no crossing in progress ends at a goal in $B_i$.
An agent stopping in $B_i$ could block the agents behind it, which have no space reserved there.

\textbf{Condition 2} checks whether there is enough unreserved space for the crossing.
We describe the concept of reservation and its process below.
If the crossing is to another TECC \(K'\), let \(m\) be the number of non-crossing agents on \(a_i\)'s route. The crossing is allowed only if \(K'\) has at least \(m+1\) unreserved empty cells.
If the crossing is to a goal \(g'\) inside \(B_i\), we count the non-crossing agents on \(a_i\)'s route in the same way.
We then check whether there is enough empty space in \(B_i\), starting from \(g'\) and proceeding in the direction away from \(a_i\).
If there is not, we check whether TECCs connected to \(B_i\) beyond \(g'\) has sufficient unreserved empty cells for the overflow agents.
If no such TECC exists, for example, in a dead-end branch, or all such TECCs are full, the crossing is not allowed.

\textbf{Condition 3} checks whether the flow in each corridor along the route is compatible with \(a_i\)'s travel direction.
Each corridor has one of three flow states: either of the two travel directions, or no flow.
A crossing is possible only if every corridor’s flow is either in the direction \(a_i\) intends to travel or is no flow.

A \emph{cross} is initiated only if all three conditions are satisfied.
When it is, all agents that \(a_i\) needs to push are treated as crossing agents as well.
We say that \(a_i\) is \emph{stuck} if Condition 2 fails.
If Condition 1 or 3 fails, a crossing is already in progress, and the traveller can wait for it to finish.
Once committed, every crossing is guaranteed to finish.

\paragraph{Reservation}
We reserve space for the travelling agent \(a_i\) and for any agents on its route if the route ends at \(K'\).
If the route instead ends at \(g'\) in \(B_i\), we reserve space for the overflow agents.
Once an empty cell is reserved, no other agent may reserve it.
For example, suppose \(K'\) has one unreserved empty cell and is connected to branch components \(B_i\) and \(B_j\).
If a traveller \(a_i\) from \(B_i\) reserves that cell, no other agent from either branch may reserve it, even if \(a_i\) will not arrive for many timesteps.

A reservation does not specify a particular cell, so agents already in the TECC may still occupy any of its empty cells.
The travelling agent is guaranteed to reach \(K'\) or \(g'\), because travelling agents always outrank non-travelling agents in the TECC’s PIBT and can therefore push their way into \(K'\), even when the empty cell is not at its entrance.

\paragraph{Corridor flow}
In addition to checking reservations, we check the flow direction of each corridor along the route.
Note that we consider a single edge branch connecting two TECCs as a corridor with size 0 in this case even if it doesn't contain any degree-two vertices.
Each corridor maintains a \emph{list} of agents travelling along it or about to do so.
When \(a_i\) commits to a crossing, it joins the list for every corridor on its route.
It leaves each list once it has finished traversing the corridor.
A corridor has no flow when its list is empty.

\begin{figure}[t]
\centering
\includegraphics[width=\linewidth]{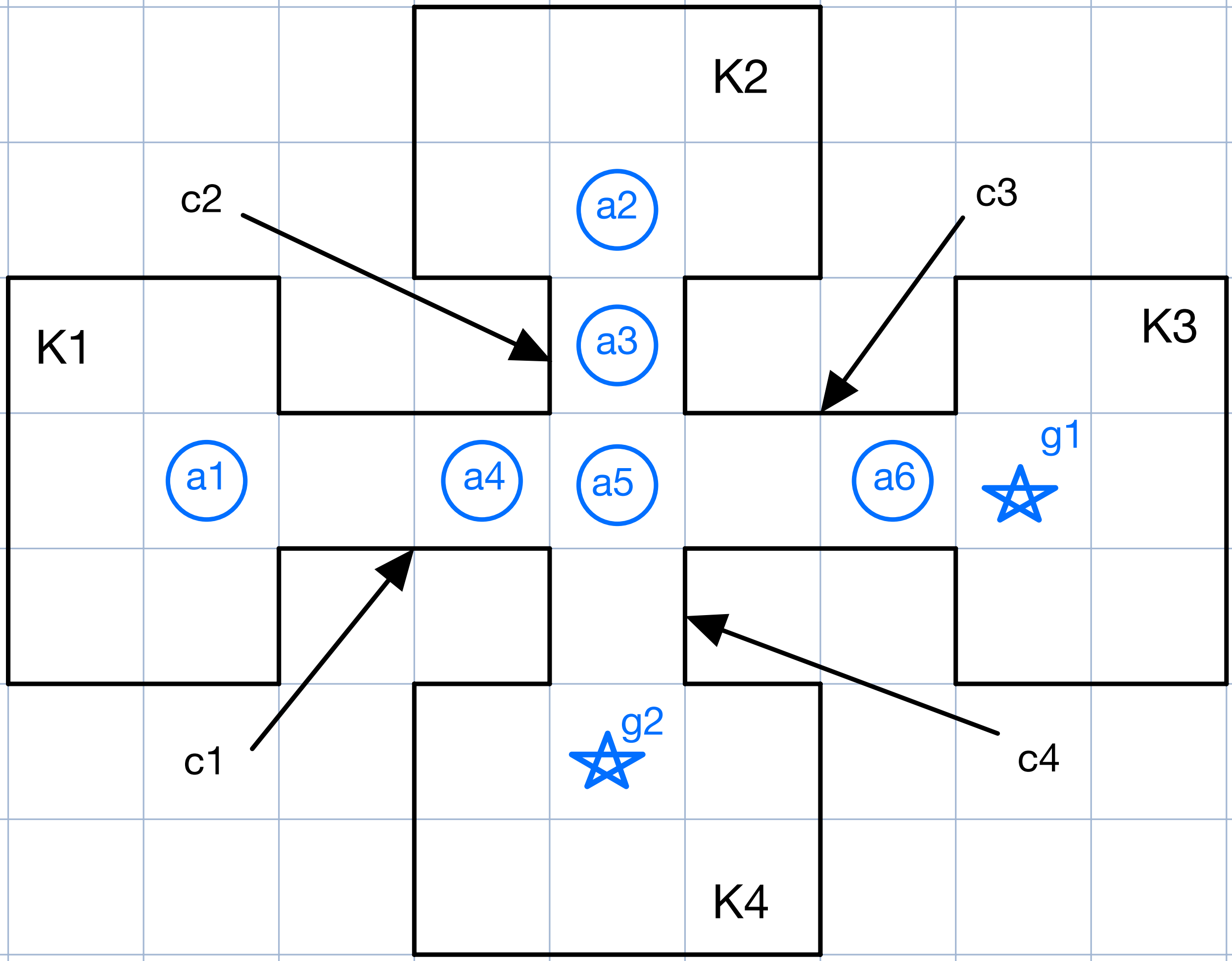}
\caption{
In this example, $a_1$ makes the cross from $K_1$ to $K_3$ first, then $a_2$ makes the cross to $K_4$.
}
\label{fig:cross}
\end{figure}

\paragraph{Example of Cross}
The combination of reservation and corridor-flow checks allows multiple travelling agents to make progress along the same branch while guaranteeing that every committed cross will finish.
Figure~\ref{fig:cross} illustrates concurrent crossings in branch component \(B_1\), which connects four TECCs, \(K_1\)–\(K_4\).

Suppose \(a_1\) initiates a cross, followed by \(a_2\).
Agents \(a_3\)–\(a_6\) have already reached their goals, so they move only when pushed.
\(K_3\) and \(K_4\) are empty, while \(K_1\) and \(K_2\) each contain one agent: \(a_1\) and \(a_2\), respectively.

When \(a_1\) attempts to cross, no other crossing agent in \(B_1\) has a goal in \(B_1\), so Condition 1 is satisfied.
Agents \(a_4\)–\(a_6\) are on \(a_1\)'s route, so \(a_1\) needs four unreserved empty cells in \(K_3\): one for itself and one for each of those agents.
\(K_3\) has enough space, so Condition 2 is satisfied.
Since \(\mathcal{C}_1\) and \(\mathcal{C}_3\) have no flow, Condition 3 is also satisfied.

With all three conditions satisfied, we reserve four empty cells in \(K_3\).
Agent \(a_1\) joins the lists for \(\mathcal{C}_1\) and \(\mathcal{C}_3\), while \(a_4\) and \(a_5\) join the list for \(\mathcal{C}_3\).
The cross for \(a_1\) and agents \(a_4\)–\(a_6\) then begins.

In the same timestep, \(a_2\) attempts to cross to \(K_4\).
The only crossing agent in \(B_1\) is travelling to \(K_3\), so Condition 1 is satisfied.
Agent \(a_2\) sees \(a_3\) and \(a_5\) on its route.
Since \(a_5\) is already a crossing agent with space reserved in \(K_3\), only \(a_3\) needs to be considered for this crossing.
And \(K_4\), has enough unreserved space for both $a_2$ and $a_3$.
It does, so Condition 2 is satisfied.
Since \(\mathcal{C}_2\) and \(\mathcal{C}_4\) have no flow, Condition 3 is also satisfied.
We reserve one empty cell for \(a_3\) in \(K_4\), and both \(a_2\) and \(a_3\) join the lists for \(\mathcal{C}_2\) and \(\mathcal{C}_4\).
The cross for \(a_2\) and \(a_3\) then begins.

\begin{algorithm}[t]
\caption{\arterial }%
\label{alg:arterial}
\begin{algorithmic}[1]
\REQUIRE graph $G$; start configuration $C_0$; goal configuration $D$
\STATE split $G$ into TECCs and branches; build the skeleton tree
\STATE $X\gets\emptyset$ \COMMENT{crossings in progress}
\WHILE{some agent has not reached its goal}
    \FORALL{travellers $a_i$ on their exit door or a corridor cell and in no crossing, by priority}
        \STATE \textsc{Cross}$(a_i)$
        \STATE commit 1-step of crossing moves
        \STATE remove the crossings that have ended from $X$, and release the cells they still reserve
    \ENDFOR
    \IF {any agent in Deliver call}
        \STATE commit deliver moves
    \ENDIF
    \FORALL{TECC $K_i$}
    \STATE one PIBT step in each $K_i$
    \ENDFOR
    \IF{$X=\emptyset$ and every traveller is stuck}
        \STATE \textsc{Deliver}$(a_i)$ for one traveller $a_i$
    \ENDIF
\ENDWHILE
\STATE \textcolor{blue}{PMR from the current configuration $C_1$ to $D$} \COMMENT{\arterial only}
\end{algorithmic}
\end{algorithm}

\paragraph{Deliever Operator.}
\label{sec:deliver}
If no crossing is in progress and every traveller is stuck because none has enough room to cross, then no crossing can start. Algorithm~\ref{alg:arterial} responds by calling the Deliver operator for any one of the stuck agents.

The Deliver operator computes a path on the skeleton and decomposes the path on route through the branch into corridor traversal between intersections, TECCs or to goal $g'$.
For each corridor traversal, it determines the number of empty cells required.
This is the largest number required among all corridor traversals based on cases in Table~\ref{tab:required_blanks}.
It then coordinates the movement of empty cells from other components to the corridor, ensuring that the entire corridor is evacuated.
Moves that bring empty cells to the corridor have priority over all other moves.
Once the corridor is empty, \(a_i\) makes the crossing.
If \(a_i\) has not yet reached its goal, the Deliver operator uses PIBT to move it from the entrance of \(K'\) to its goal, if the goal lies in \(K'\), with \(a_i\) assigned the highest priority.
Otherwise, it moves \(a_i\) to the exit of \(K'\) for its next crossing and traversal on the branch corridor by corridor by evacuating the next corridor.
This step is repeated until when \(a_i\) reaches its goal.
All moves from Deliever operator come first in every timestep of the call, while the other unaffected agents can move by PIBT inside their TECCs.
No crossing starts while \textsc{Deliver} runs.
\textsc{Deliver} may push other agents out of their homes, making them travellers again, but each call brings one more agent onto its goal for the first time, so there are at most $p$ calls.
\begin{table}[t]
\centering
\small
\begin{tabular}{@{}p{2.8cm}p{3.6cm}c@{}}
\hline
Case & why & Blanks \\
\hline
TECC $\to$ TECC & $\ell$ + first cell of the next TECC & $\ell+1$ \\
TECC $\to$ $g'$ & corridor up to $g'$ & $\ell$ \\
TECC $\leftrightarrow$ intersection & $\ell$ + intersection, side cell & $\ell+2$ \\
intersection $\to$ intersection & intersection, corridor, next intersection, side cell & $\ell+3$ \\
intersection $\to$ $g'$ & intersection, corridor up to $g'$ & $\ell+1$ \\
\hline
\end{tabular}
\caption{Required blanks for each case, where $\ell$ is the size of the corridor connecting the intersection, TECC or $g'$. We derive this table from \citet{Yu2015PebbleRotate}.}
\label{tab:required_blanks}
\end{table}

\subsection{Finishing Stage}
\label{sec:plus}
Running the algorithm until every agent has reached its goal at least once provides a reachability guarantee.
This is useful for many lifelong applications discussed in the introduction. We call this variant of \arterial: \arterialR.

For classical MAPF, where all agents must finish at their goals at the same time, as in computer games or formation control, \arterial uses the configuration \(C_1\), reached when the last agent first reaches its goal, as a new start configuration.
PMR then plans from \(C_1\) to \(D\).
This is not a fresh run: both stages use the same decomposition in the pre-processing, which is built once, before the \arterialR stage.
The cost is the usual sum of costs, with each agent’s cost measured by the last time it enters its goal.
Theorem~\ref{thm:complete} establishes that \arterial is complete.

If polynomial running time or the completeness guarantee is not required, another MAPF solver can instead be used for this finishing stage.
By this point, the problem is mostly solved: most agents are already at their goals, and the rest tend to be close.

\subsection{Hierarchical heuristic}
We introduce a hierarchical heuristic as an implementation trick to reduce the memory usage.
Many modern MAPF solvers use distance tables to guide the search, but computing and storing a full-map distance table for every agent can be expensive.
The decomposition used for hierarchical planning also lets us compute and store these heuristics hierarchically.
For each TECC \(K\), we compute only \(x+g\) distance tables, where \(x\) is the number of exit doors and \(g\) is the number of goals in \(K\).
For each branch connecting \(b\) TECCs, we compute only \(\binom{b}{2}\) pairwise distance tables.
During planning, each agent queries the heuristic tables local to its region rather than a global table.
This substantially reduces memory usage from our experiment.

Single agent search uses similar hierarchical abstraction to speed up the search.
The gateway heuristic partitions a map into areas and precomputes distances between the gateways connecting them~\cite{Bjornsson2006Gateway}.
TRANSIT precomputes distances between transit nodes, a small set of vertices that every long shortest path passes through~\cite{Bast2007Transit}; it has also been applied to game maps~\cite{Antsfeld2012Transit}.
Our TECCs and exit doors play roles similar to those of areas and gateways.
However, because the skeleton is a tree, the doors between any two TECCs are fixed, so no door-to-door distance table is needed.
Entrants in the League of Robot Runners~\cite{chan2024league} face the same memory limit.
Puzzle Heuristics stores distances only between the pivots of small areas~\cite{Lee2024Puzzle}.
ASH, a 2026 entrant, stores for each square tile the distance from every cell to that tile, and uses the larger of this distance and the Manhattan distance~\cite{Suarez2026ASH}.
Both methods estimate distances, whereas ours are exact.

\section{Theoretical Analysis}
\label{sec:theory}
We now show that \arterialR brings every agent to its goal when reachable, and that \arterial is complete.
Our results depend on a suitable partitioning of the graph into TECCs and branches. Such a partitioning is always possible for any undirected graph~\cite{Yu2015PebbleRotate}.%
The partitioning thus requires $O(n+|E|)$ time~\cite{Tarjan1972}.

\label{sec:guarantees}
\begin{lemma}[Delivery]
\label{lem:deliver}
If agent $a$'s goal is reachable, \textsc{Deliver}$(a)$ brings $a$ into its home, or onto its goal if that is a corridor cell,
in at most $O(nL\mathcal{T}\mathcal{C})$ moves, where $L$ is the size of the longest corridor in the skeleton, $\mathcal{T}$ is the number of components in the skeleton and $\mathcal{C}$ is the maximum number of corridors in a branch.
\end{lemma}
\begin{proof}
\textsc{Deliver(a)} operation reasons on the position of agent $a$ and blanks in the map.
A corridor cell $v$ splits the skeleton into one \emph{side} per skeleton neighbour, and while $a$ is on $v$, a blank can move anywhere on its own side but cannot change side.
In order for agent $a$ to move within the TECC to the exit door of the branch that leads to the next component $K'$, it can form a cycle through $a$'s current position and the door cell in $O(V)$.
We then rotate the cycle until $a$ is in position.
A bridge lies on no cycle, so to exit the TECC $a$ crosses one bridge only into an empty vertex of an adjacent branch.
Therefore, $a$ can hop to the next TECC $K'$ needing at most $L+3$ blanks on the corridor for $a$ to traverse on the branch that connects $K$ and $K'$ via corridors.
Each blank can be brought to the necessary location in $|V|$ in the worst case; thus it takes $L*|V|$ to ready a hope for an agent from $K$ to $K'$.
Thus it takes at most $O(2*|V|+(L+3)*|V|*\mathcal{C})$, i.e., $O(L*n*\mathcal{C})$ to travel on a branch and component.
Therefore, it takes at most $O(nL\mathcal{T}\mathcal{C})$ to \textsc{Deliver}$(a)$.
\end{proof}

\begin{lemma}[Homes]
\label{lem:home}
Outside \textsc{Deliever} operator, no agent leaves its home, and an agent that is not a traveller never becomes one.
\end{lemma}
\begin{proof}
Since forbid agent leaving TECC in low-level policy, an agent leaves a TECC only as traveller that is called by \textsc{Cross} operator, so no agent leaves its home.
An agent that is not a traveller is in its home or has reached its goal, and once achieved both stay true.
\end{proof}

\begin{lemma}[Crossings finish]
\label{lem:finish}
Outside of \textsc{Deliver}, any crossing agent $a$ always finishes within $(L+1)$ moves once started for a route of $L$ cells.
If multiple agents crossing together (follower agents), the crossing finishes within $(L+1)^2$
\end{lemma}
\begin{proof}
\arterial only commits to a crossing when the traveller agents reserved sufficient empty cells before it leaves previous TECC.
And the crossing agent outranks every PIBT move it meets.
Therefore a crossing finishes within $(L+1)$ once it starts.
When follower presents it walks behind the agents of the crossing, none of which stops on a corridor cell of its route, into a reserved cell of $K'$ or onto its own goal, so it never blocks them.
When the last traveller joins, at most $L$ agents are on the corridor cells and one on the exit door, as when a crossing starts, so while no crossing starts or is joined, one in progress finishes within $(L+1)^2$ timesteps.
\end{proof}

\begin{lemma}[Stuck crossings]
\label{lem:stuck}
When there is no crossing in progress, and if no traveller's crossing has room, then no crossing will ever be possible without \textsc{Deliver}
\end{lemma}
\begin{proof}
With no crossing in progress, nothing is held or reserved, and room depends only on how many agents stand in each TECC and on the corridor cells, which only crossings change.
So if no crossing has room, none ever will without Deliver procedure.
\end{proof}

\begin{theorem}[Reachability]
\label{thm:reach}
On any connected finite graph, including every grid, if every goal is reachable, Algorithm~\ref{alg:arterial} brings every agent to its goal at least once.
It takes $O(p^2n^3)$ timesteps besides at most $p$ runs of Deliver calls, each of polynomial length.
\end{theorem}
\begin{proof}
An agent in its home stays there outside the Deliver procedure (Lemma~\ref{lem:home}), and PIBT on its home brings it to its goal (Theorem~\ref{thm:pibt}, applied to that TECC).
A traveller moves toward its goal by crossings while they have room.
Every crossing finishes and takes its travellers closer to their goals on the skeleton (Lemma~\ref{lem:finish}), so each traveller takes part in at most $n+1$ crossings.
Once the crossings are stuck, they stay stuck (Lemma~\ref{lem:stuck}), and in the worst case \textsc{Deliver} operator delivers the travellers one by one.
So each run of \textsc{Deliver} operator brings its traveller into its home, or onto its goal if that is a corridor cell (Lemma~\ref{lem:deliver}), and PIBT on its home then brings it to its goal.
A run may push other agents out of their homes, making them travellers, but it brings one more agent to its goal, and an agent that has reached its goal stays counted.
So \textsc{Deliver} runs at most $p$ times.
Between two calls of \textsc{Deliver}$(a)$, each traveller takes part in at most $n+1$ crossings, so there will be at most $O(pn)$ crossings.
Two such events are at most $O(n+1)^2$ timesteps apart: a crossing in progress finishes within that time (Lemma~\ref{lem:finish}), and with none in progress one starts within $p\cdot\mathrm{diam}+1\le(n+1)^2$ timesteps, or none ever will and \textsc{Deliver} runs (Lemma~\ref{lem:stuck}).
So each of the at most $p+1$ stretches between runs lasts $O(pn^3)$ timesteps, and the clock runs for $O(p^2n^3)$ timesteps in all.
After the last run, no more crossing or delievery are requires, as all agents are at their home or reached their goal and PIBT brings every agent in its home to its goal.
\end{proof}

\textsc{Deliver} operator alone would prove Theorem~\ref{thm:reach}: deliver each agent in turn, and take it to its goal with PIBT on its home.
PIBT in every TECC here is only contributing to the solution cost from a theoretical perspective.

\label{sec:completeness}
\begin{theorem}[Completeness]
\label{thm:complete}
On any connected graph, if $D$ is reachable, \arterial returns a plan that ends in $D$, in polynomial time.
In its plan, every agent first reaches its goal when it does in the plan of \arterialR.
\end{theorem}
\begin{proof}
\arterial concatenates two plans: that of \arterialR, from the start to the configuration where it stops, and that of PMR, from there to $D$.
For completeness only the second matters, since PMR is complete and runs in $O(n^3)$ time~\cite[Theorem~7]{Yu2015PebbleRotate}.
The first stage only has to terminate in polynomial time, which is proven in Theorem~\ref{thm:reach}.
\end{proof}

\section{Empirical Evaluation}
\begin{figure*}[h]
\centering
\includegraphics[width=\textwidth]{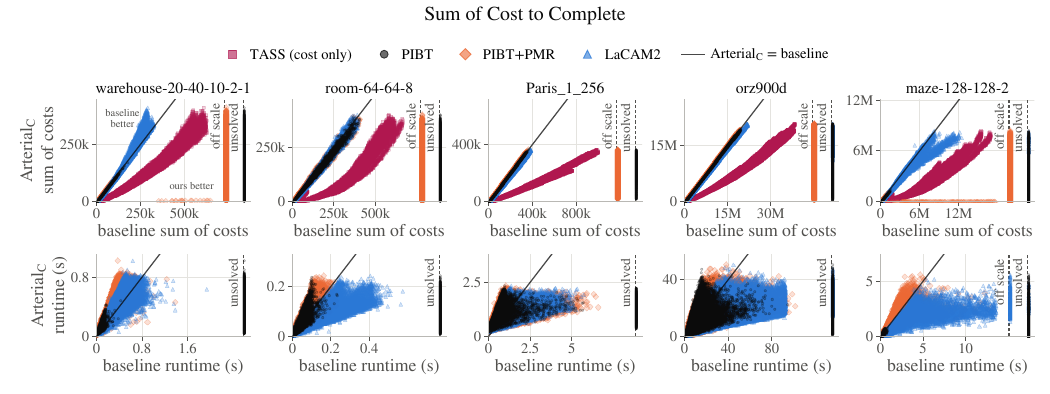}
\caption{
Each point is one instance: x is a baseline's sum of costs (top) or runtime (bottom), and y is \arterial's.
Below the diagonal, \arterial does better.
Off-axis values lie on the ``off scale'' line; unsolved runs on ``unsolved''.}
\label{fig:results}
\end{figure*}
\label{sec:eval}
\subsubsection{Setup}
To evaluate \arterial’s solution quality and scalability, we ran experiments on 407,500 instances on five maps from standard MAPF domains~\cite{stern2019mapf}: \texttt{warehouse-20-40-10-2-1} (warehouse), \texttt{room-64-64-8} (rooms), \texttt{Paris\_1\_256} (city), \texttt{orz900d} (game), and \texttt{maze-128-128-2} (maze). Further results for \arterialR are provided in the supplementary.

We compared \arterial against several baselines: PIBT, a leading policy-based solver; PIBT+(PMR), which augments PIBT with the fallback mechanism introduced by \citet{Okumura2022PIBT}; and LaCAM2, a leading anytime-optimal solver known for its scalability.
We implemented Tarjan, PMR, and \arterial in C++.
For PIBT and LaCAM2, we used the open-source C++ implementations provided by
their authors.\footnote{\url{https://github.com/Kei18/}}
Because we could not find a publicly accessible implementation of TASS, we
report its solution costs from the MAPF tracker~\cite{Shen2023Tracker} rather
than runtime results.

All experiments ran on an AMD EPYC server with 128 GB RAM and a 90-second time limit. For PIBT+(PMR), we set the threshold for switching to the PMR fallback solver to the largest makespan observed for \arterial. This gives PIBT+ ample opportunity to solve each instance. Because there is no established bound or policy for when to switch—and switching earlier may produce a much longer plan—we use this threshold as a rule of thumb.

\begin{table}
\centering
\footnotesize
\setlength{\tabcolsep}{3.5pt}
\begin{tabular}{@{}lrrrrr@{}}
\hline
 & & PIBT & \multicolumn{3}{c@{}}{Median cost ratio (baseline/ours)} \\
\cline{4-6}
Family & Instances & solved & PIBT & TASS & PMR \\
\hline
warehouse & 47,740 & 19.0\% & 1.00 & 2.23 & 1,011 \\
room & 32,610 & 71.4\% & 1.01 & 2.96 & 550 \\
city & 51,390 & 90.9\% & 0.99 & 3.24 & 1,423 \\
game & 186,070 & 74.1\% & 1.00 & 2.35 & 3,567 \\
maze & 89,690 & 22.5\% & 1.00 & 3.00 & 1,061 \\
\hline
all & 407,500 & 58.2\% & 1.00 & 2.53 & 1,238 \\
\hline
\end{tabular}
\caption{\arterial (Ours),
PMR and TASS solve every instance. PIBT's ratio is on co-solvable instances.}
\label{tab:complete}
\end{table}

\subsubsection{Success rate and plan cost}
Figure~\ref{fig:results} and Table~\ref{tab:complete} report the success rates and solution quality. \arterial, TASS and PMR solve all 407,500 instances vs. 58.2\% for PIBT.

On \texttt{warehouse-20-40-10-2-1}, a map with no bridges, PIBT brings every agent to its goal in every instance. However, it places all agents at their goals simultaneously in only 19.0\% of instances. This gap reflects PIBT’s livelock behavior: an agent’s priority resets upon reaching its goal, allowing two agents to repeatedly push each other away from their goals.
For co-solvable instances \arterial achieves a cost within approximately 1\% of PIBT’s.%
The gap is larger compared with the other polynomial-time solvers. TASS has a median cost 2.53 times that of \arterial, and its cost is higher on all but three of the 407,500 instances. PMR’s median cost is 1,238 times higher. Including PMR in the plot would make it unreadable or place all other points off scale, so we report PMR’s results in the appendix.

\arterialR is an online algorithm that plans one timestep at a time, making it suitable for real-time applications. PIBT, PMR, and TASS also plan online, but PMR and TASS move only one agent at a time, which limits their practicality in most applications.
Our median runtime per timestep is approximately 0.1–0.2 ms, except on the substantially larger game map, where instances contain nearly 7,000 agents. The runtime overhead over PIBT is only a few percent; most computation time is spent on the PIBT runs.

\begin{table}
\centering
\footnotesize
\setlength{\tabcolsep}{3.5pt}
\begin{tabular}{@{}lrrrrrr@{}}
\hline
 & \multicolumn{2}{c}{90th percentile} & \multicolumn{2}{c}{Maximum} & & \arterialR \\
\cline{2-3}\cline{4-5}
Family & PIBT & A.R & PIBT & A.R & Equal & farther \\
\hline
warehouse & 9 & 10 & 21 & 120 & 20.1\% & 42.7\% \\
room & 3 & 7 & 116 & 28 & 10.9\% & 79.7\% \\
city & 6 & 9 & 332 & 30 & 2.9\% & 61.4\% \\
game & 6 & 3 & 2,895 & 9 & 17.2\% & 24.4\% \\
maze & 499 & 41 & 1,248 & 176 & 0.8\% & 77.3\% \\
\hline
all & 90 & 30 & 2,895 & 176 & 10.4\% & 54.2\% \\
\hline
\end{tabular}
\caption{Completion after reach. A.R: \arterialR.}
\label{tab:handover}
\end{table}
\begin{figure*}
\centering
\includegraphics[width=1\textwidth]{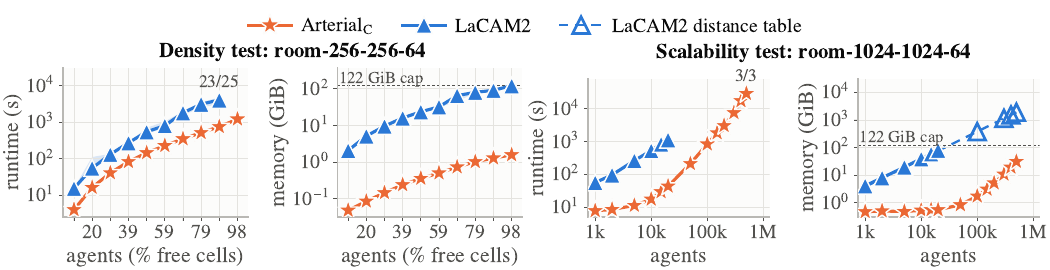}
\caption{\arterial vs LaCAM2 on dense agent problems (left two plots) and scaling to many agents (right two plots). We plot medians of 25 scenarios and
(shaded) the interquartile range. A label $s$/25 indicates partial success rate.}%
\label{fig:scal}
\end{figure*}

\subsubsection{Cost of completeness.}
After \arterialR terminates, PMR parks any remaining agents at their goals, producing \arterial.
Although invoking a pebble-motion solver may seem costly, PMR requires relatively few moves—between 8 on the city map and 218 on the maze map, with a median of 35 (Table~\ref{tab:finish}).
Compared with the first goal arrivals of \arterialR, completing the plan with PMR increases the cost of \arterial by a median of 27\%, ranging from 10\% on \texttt{Paris\_1\_256} to 41\% on \texttt{maze-128-128-2}.
This increase occurs because PMR treats all agents equally during rotations, so an agent that reached and occupied its goal well before the makespan may still be moved.

PIBT+ incurs a much larger cost to finish.
On the 58.2\% of instances that PIBT solves within its budget, its cost matches that of \arterial.
On the remaining 41.8\%, PIBT+ invokes PMR, achieving a median cost 700 times larger than \arterialR.
\arterial performs much better because, when \arterialR terminates, 99.6\% of agents are already at their goals.
Among agents that have not reached their goals, the farthest agent is often an order of magnitude closer to its goal under \arterialR than under PIBT (Table~\ref{tab:handover}).
This is partly due to \arterialR’s general reachability and to its local PIBT rule, which prevents agents from being pushed onto a branch or another TECC.

\arterialR also invokes PMR as soon as every agent has reached its goal at least once, avoiding PIBT’s livelock behaviour.
However, this can leave agents with less opportunity to return to their goals through PIBT.
For example, on the warehouse map, the farthest agent is six times farther from its goal under \arterialR than under PIBT (Table~\ref{tab:handover}).
Since the entire warehouse map forms a single TECC, this difference is due solely to PIBT continuing to run.

\subsubsection{Density and Scalability}

To assess how \arterial scales with the number of agents and map density, we compared it with LaCAM2 on two larger room maps, drawn from one of the most challenging map families (Figure~\ref{fig:scal}).
Both maps follow the design of \texttt{room-64-64-8} but scaled up.
Because LaCAM has non-polynomial runtime, we terminated it after it finds a first solution.
Results for both are shown in Figure~\ref{fig:scal}.

\paragraph{Density}
We evaluated scalability with respect to agent density on \texttt{room-256-256-64}, which contains 16 rooms and 63,527 free cells and up to 62,500 agents
(in increments of 6,250).%
Here \arterial solved all 250 instances, while LaCAM2
incurred memory-out at 89\% density. On co-solved instances LaCAM2 took 3-6x
longer, used 40-90x more memory and produced plans up to 2x longer. This
difference reflects the solvers' respective strategies: \arterial delivers
agents as early as possible whereas LaCAM2 greedily advances high-priority agents.

\paragraph{Agent count}
We evaluated scalability with respect to the number of agents on
\texttt{room-1024-1024-64}, which contains 256 rooms and 1,016,444 free cells.
We tested 25 scenarios each with between 1,000 to 400,000 agents (300 instances total),
plus three proof-of-concept instances with 500,000 agents.
LaCAM2 solved all instances with up to 20,000 agents. For each agent count, its median runtime was 8–31 times that of \arterial. LaCAM2 used 9-143x more memory and its plans were up to 16\% longer.
We estimate storing the distance tables alone would require nearly 2 TiB at 500,000 agents.
By comparison, \arterial completed the full run, including path storage, using 31.1 GiB.

\section{Conclusion}
We presented \arterial, a hierarchical approach to MAPF that combines efficient online planning with a completeness-preserving refinement stage.
Our decomposition strategy keeps memory costs low while our online progression enables fast computation of practical solutions.
\arterial compares favourably with a variety of baseline methods: incomplete policy-based solvers, complete rule-based planners and anytime optimal search. On standard benchmark problems as well as extremely challenging very dense (98\% agent occupancy) and and very large (500,000 agents) settings.

\bibliography{aaai2026}
\newpage
\appendix
\section{Pseudo code for Crossing}
\begin{algorithm}[h]
\caption{\textsc{Cross}$(a_i)$}
\label{alg:cross}
\begin{algorithmic}[1]
\REQUIRE traveller $a_i$ on its exit door or a corridor cell, in no crossing; crossings in progress $X$
\ENSURE $a_i$ starts a crossing, waits, or is stuck
\STATE $R\gets$ the route of $a_i$ on branch $B_i$, which ends in a TECC $K'$ or at $a_i$'s goal $g'$
\STATE $M\gets$ the agents on $R$ that are in no crossing; $m\gets|M|$
\IF{a crossing in $X$ ends at a goal in $B_i$}
    \RETURN wait \COMMENT{Condition 1}
\ENDIF
\IF{$R$ ends at $g'$, and the route of a crossing in $X$ meets $g'$ or the part of $B_i$ beyond it}
    \RETURN wait \COMMENT{Condition 1}
\ENDIF
\IF{a corridor on $R$ has a flow against the direction of $a_i$}
    \RETURN wait \COMMENT{Condition 3}
\ENDIF
\IF{$R$ ends at $K'$}
    \IF{$K'$ has fewer than $m+1$ unreserved empty cells}
        \RETURN stuck \COMMENT{Condition 2}
    \ENDIF
    \STATE reserve $m+1$ empty cells of $K'$
\ELSE
    \STATE $P\gets$ up to $m$ empty cells of $B_i$ beyond $g'$, nearest first \COMMENT{the pocket}
    \STATE $o\gets m-|P|$ \COMMENT{overflow agents}
    \IF{$o>0$}
        \IF{no TECC beyond $g'$ has $o$ unreserved empty cells}
            \RETURN stuck \COMMENT{Condition 2}
        \ENDIF
        \STATE reserve $o$ empty cells of such a TECC
    \ENDIF
\ENDIF
\STATE add $a_i$ and the agents of $M$ to the list of every corridor they will traverse
\STATE $X\gets X\cup\{(a_i,M)\}$ \COMMENT{the agents of $M$ now cross too}
\STATE \textbf{each timestep until $a_i$ reaches the end of $R$:} the agents of $M$ move ahead of $a_i$, into $K'$ or past $g'$ into $P$ and the reserved TECC, and $a_i$ follows along $R$
\STATE an agent leaves the list of a corridor once it has traversed that corridor
\end{algorithmic}
\end{algorithm}

\section{Runtime Breakdown Result}
\begin{table}[t]
\centering
\footnotesize
\setlength{\tabcolsep}{3pt}
\newcommand{\ao}[1]{\textcolor{red}{#1}}%
\begin{tabular}{@{}lrrrrrr@{}}
\hline
 & \multicolumn{2}{c}{Prep.(\%)} & \multicolumn{2}{c}{\arterialR(\%)} & & Step \\
\cline{4-5}
Family & \ao{Map} & Goals & \ao{Global policy} & PIBT & \ao{Finish} & (ms) \\
\hline
warehouse & \ao{16.1} & 60.9 & \ao{0.3} & 15.8 & \ao{6.9} & 0.11 \\
room & \ao{15.0} & 24.3 & \ao{2.9} & 51.3 & \ao{6.3} & 0.11 \\
city & \ao{35.1} & 54.1 & \ao{0.2} & 6.8 & \ao{3.8} & 0.13 \\
game & \ao{7.7} & 46.9 & \ao{1.0} & 42.7 & \ao{1.7} & 1.47 \\
maze & \ao{4.3} & 17.8 & \ao{4.0} & 68.8 & \ao{5.0} & 0.29 \\
\hline
all & \ao{8.3} & 46.3 & \ao{1.0} & 42.5 & \ao{1.8} & 1.16 \\
\hline
\end{tabular}
\caption{Runtime breakdown in percentage and per-step time in ms Prep.: preprocessing. Map: map partition. Goals: the distance tables. Global policy: crossing and Deliver calls. and PIBT: PIBT moves. Finish: the PMR stage. The columns in red are the parts only \arterial adds. Step: the mean time of one \arterialR timestep; The row all is dominated by game, which takes 94\% of the time.}
\label{tab:time}
\end{table}

\section{Cost of finishing Result}
\begin{table}[]
\centering
\footnotesize
\setlength{\tabcolsep}{3.5pt}
\begin{tabular}{@{}lrrrrr@{}}
\hline
 & \arterialR & \multicolumn{2}{c}{\arterial} & \multicolumn{2}{c@{}}{PIBT+} \\
\cline{3-4}\cline{5-6}
 & & PMR & cost & hands & cost \\
Family & cost & moves & ratio & over & ratio \\
\hline
warehouse & 91,460 & 189 & 1.38 & 81.0\% & 572 \\
room & 35,764 & 10 & 1.24 & 28.6\% & 363 \\
city & 113,977 & 8 & 1.10 & 9.1\% & 1,031 \\
game & 4,134,450 & 26 & 1.25 & 25.9\% & 4,867 \\
maze & 587,708 & 218 & 1.41 & 77.5\% & 644 \\
\hline
all & 629,890 & 35 & 1.27 & 41.8\% & 700 \\
\hline
\end{tabular}
\caption{The cost of finishing. \arterialR cost: the median SoC, each agent counted to its first arrival.
PMR moves: the median number of moves in \arterial's PMR stage.
Cost ratio: the cost ratio of the same \arterialR instance.
PIBT+ hands over: percentage of instances that finished by PMR.
PIBT+'s cost ratio is taken over those instances.}
\label{tab:finish}
\end{table}

\section{Full Results}
\label{sec:full}
\begin{figure*}[t]
\centering
\includegraphics[width=\textwidth]{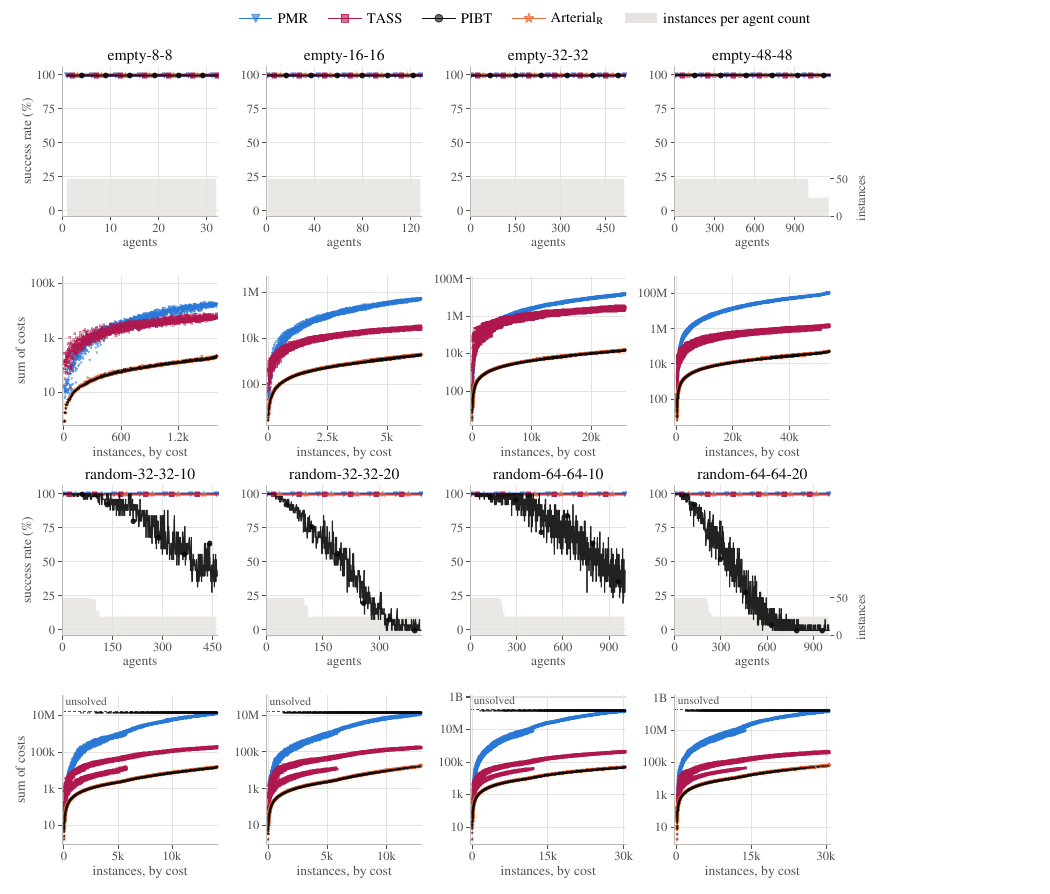}
\caption{The empty maps (top two rows) and the random maps (bottom two rows). The empty maps have no bridge.}
\label{fig:full-1}
\end{figure*}

\begin{figure*}[t]
\centering
\includegraphics[width=\textwidth]{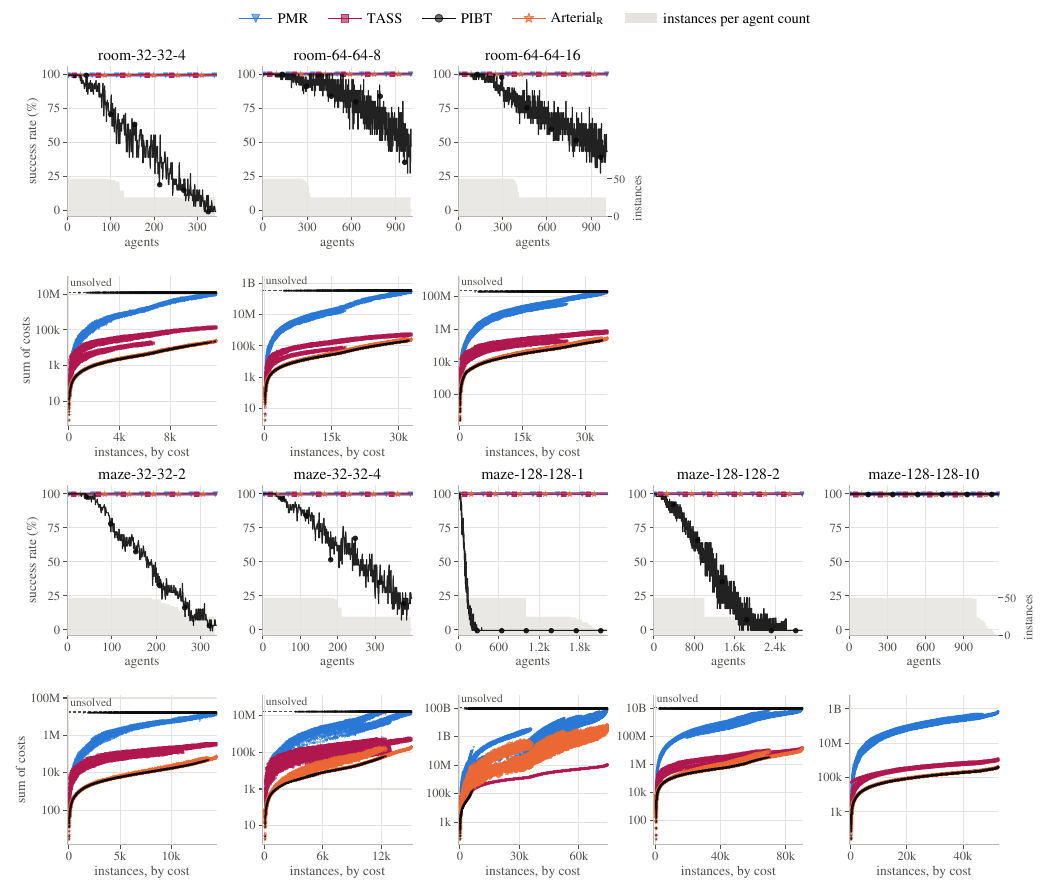}
\caption{The room maps (top two rows) and the maze maps (bottom two rows). maze-128-128-10 has no bridge;
maze-128-128-1 has no TECC.}
\label{fig:full-2}
\end{figure*}

\begin{figure*}[t]
\centering
\includegraphics[width=\textwidth]{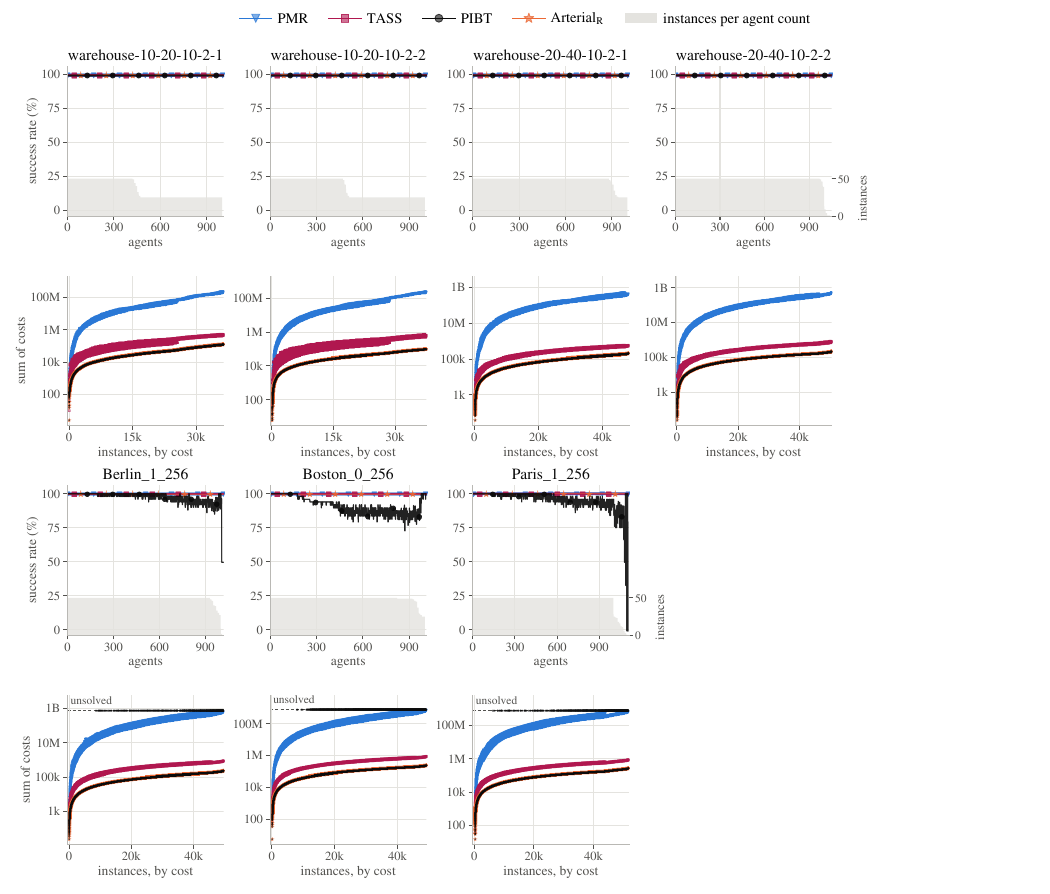}
\caption{The warehouse maps (top two rows), which have no bridge, and the city maps (bottom two rows).}
\label{fig:full-3}
\end{figure*}

\begin{figure*}[t]
\centering
\includegraphics[width=\textwidth]{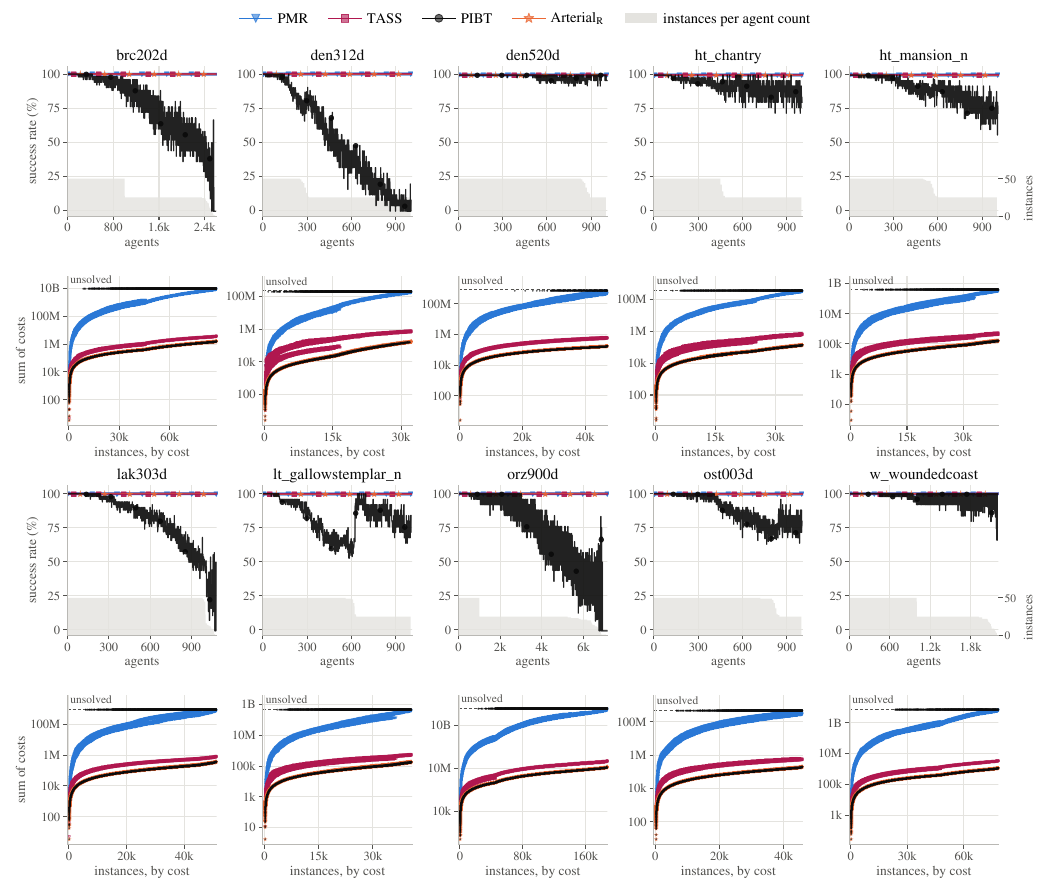}
\caption{The game maps.}
\label{fig:full-4}
\end{figure*}

Figures~\ref{fig:full-1}--\ref{fig:full-4} show reachability on all 33 maps of the MAPF Tracker. For each map, the
upper plot gives the share of instances solved at each number of agents, and in grey the number of instances there
(right axis); the lower plot gives the sum of costs of each instance, with the instances in order of their cheapest
cost, and unsolved runs on the dashed line. The setup is the same as experiment section's description. \arterialR and PIBT run until every agent has stood on
its goal, and count each agent until it first reaches its goal; PMR and TASS count it until every agent is home.

\begin{figure*}[t]
\centering
\includegraphics[width=\textwidth]{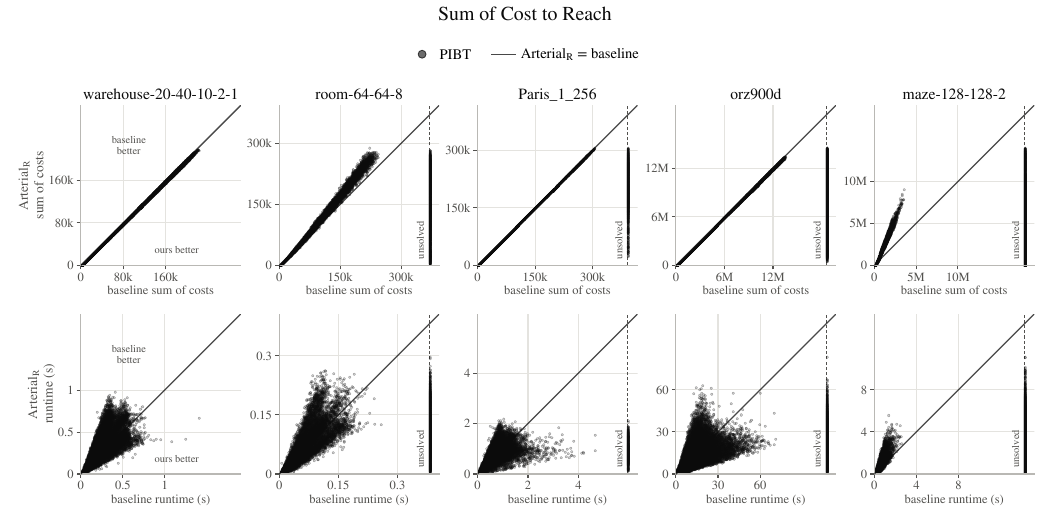}
\caption{Reachability on the five maps of Table~\ref{tab:complete}, one per family; warehouse-20-40-10-2-1 has no
bridge. Each point is one instance: x is PIBT's sum of first-arrival times (top) or runtime (bottom), and y is
\arterialR's, from the same runs and so under the same load. Below the diagonal, \arterialR does better.
Each axis runs from zero to just past the largest value of either planner. The instances that PIBT does not solve lie
on the dashed line.}
\label{fig:reach-diag}
\end{figure*}

Figure~\ref{fig:reach-diag} compares \arterialR with PIBT instance by instance, on the five maps of
Table~\ref{tab:complete}.

\section{Number of deliver calls}
Although \textsc{Deliver} calls may seem undesirable because they reduce the problem to pebble motion and move agents one at a time.
They are rare triggered in practice~\ref{tab:deliver}, fewer than 10\% of instances use \textsc{Deliver}, except in Maze, and even there, it is invoked only a few times per run.
Even when they are triggered, it typically is only a dozen of steps.

\begin{table}[t]
\centering
\footnotesize
\setlength{\tabcolsep}{3.5pt}
\begin{tabular}{@{}lrrrr@{}}
\hline
 & Instances & \multicolumn{2}{c}{Calls per instance} & \textsc{Deliver} \\
\cline{3-4}
Family & with a call & mean & max & steps \\
\hline
warehouse & 0.0\% & 0.00 & 0 & -- \\
room & 0.0\% & 0.00 & 0 & -- \\
city & 1.0\% & 0.01 & 1 & 12 \\
game & 7.5\% & 0.09 & 2 & 5 \\
maze & 33.8\% & 0.55 & 7 & 15\\
\hline
all & 11.0\% & 0.16 & 7 & 11 \\
\hline
\end{tabular}
\caption{Number of \textsc{Deliver} calls during \arterialR. Steps: median timesteps per \textsc{Deliver} call.}
\label{tab:deliver}
\end{table}

\end{document}